%% file: paper.tex
\PassOptionsToPackage{english}{babel}   
\documentclass{volcanica-template}
\let\cite\supercite
\nonstopmode
\nolinenumbers
\usepackage{xspace}
\usepackage{amsmath}
\usepackage{mathtools,bm}
\usepackage{booktabs,longtable,array,multirow}
\usepackage{tikz}
\usetikzlibrary{arrows.meta,positioning,fit,backgrounds}
\newcommand{\lng}{\ln\gamma^{\infty}}
\newcommand{\ginf}{\gamma^{\infty}}
\newcommand{\mosced}{MOSCED\xspace}
\newcommand{\om}{\texttt{openMOSCED}\xspace}
\newcommand{\Mo}[1]{\textsf{M#1}}
\input{numbers}   
\input{numbers_mix}
\input{numbers_w}   
\input{numbers_vol} 
\input{numbers_bhc} 

\newcommand{\ArticleType}{Research article}

\newcommand{\Title}{
openMOSCED: A Predictive Open-Source Group-Contribution Model for Neutral Molecules and Ionic Liquids
}
\newcommand{\shortTitle}{openMOSCED for Neutral Molecules and Ionic Liquids}
\newcommand{\Author}{M\"uller et al.,}

\author[{{\affiliation{1}}}]
{\orcidaffil{0000-0003-1684-6994}~
Simon M\"uller}
\author[{{\affiliation{2}}}]
{
Edgar Ivan Sanchez Medina}
\affil[{{\affiliation{1}}}]{
Institute of Thermal Separation Processes,
Hamburg University of Technology,
Hamburg, Germany
}
\affil[{{\affiliation{2}}}]{
Max Planck Institute for Dynamics of Complex Technical Systems,
Magdeburg, Germany
}

\author[{{\affiliation{2}}}] 
{Priscilla Debanhi Ensley Solis}

\begin{document}

\FrontMatter{
\input{sections/abstract}
}
[]%
{
\vspace{1.5\baselineskip}
{Modified separation of cohesive energy density}
{Ionic liquids}
{Group contribution}
{Solubility parameters}
}

\section{Introduction}\label{sec:introduction}
\input{sections/introduction}

\section{Model}\label{sec:model}
\input{sections/model}

\section{Data and parameterization}\label{sec:methods}
\input{sections/methods}

\section{Results and discussion}\label{sec:results}
\subsection{Mixing rule from ion to IL parameters}\label{sec:mixing}
\input{sections/mixing}

\input{sections/results}

\section{Conclusions}\label{sec:conclusions}
\input{sections/conclusions}

\Contributions{
S.M.: conceptualization, methodology, software, investigation, formal analysis, visualization, writing -- original draft, writing -- review \& editing.
E.I.S.M.: data curation, investigation (data gathering), validation (evaluation of the data and results), writing -- review \& editing.
P.D.E.S.: data curation (data cleaning), investigation (data gathering), writing -- review \& editing.
}

\Acknowledgments{
We are thankful for the contributors of the Datathon, Max Planck Institute for Dynamics
of Complex Technical Systems, 17.01.2025: Shehab Uddin, Vishal Singh, Muhammad Hassan Tahir, Mohadeseh Ilkhani, Jonas Sleeba Varghese, Adithya Aravind, Vyshnavi Veeravalli, Vijay Kumar Yerramsetti, Vivek Inna, Vipul Sharma, Tharun Katineedi, Salman Ahmad, Ravi Sai Prasanna Kumar Gedala, Mohammad Pourghafari, Carlos Espinoza, Faaiz Muhammad Mehboob Khan, Bharath Nagarajan, Christoph Griehl, Shakiba Jahansiri, Hantao Yu and Linmin Li.
}

\DataAvailability{
The Python package \om, which predicts $\ginf$ from the SMILES or names of solute and solvent with any of the seven parameter
sets described here and selects the most accurate applicable one automatically, includes all fitted parameters and is
provided in the Supporting Information. The Supporting Information also contains the parameter tables, the group
definitions, the complete error statistics of all models and validation schemes, and the fitting code. The complete data set (95,127 entries with references, documented corrections and the flags of the entries not used in
the fits) is provided in the Supporting Information as \texttt{idac\_dataset.csv.gz}; it is not part of the package.
}

\section*{Declaration of generative AI use}
During the preparation of this work the authors used Claude (Anthropic) to build the \om package, to prepare the figures, and to copy-edit sections of the
manuscript. The authors reviewed and edited the content as needed,
verified all numerical results and references, and take full responsibility for the content of the published article.

\EndMatter

\end{document}

%% file: numbers.tex
\newcommand{\NparMzero}{6{,}201\xspace}
\newcommand{\maeMzerofitIL}{0.135\xspace}

\newcommand{\mdapeMzerofitIL}{9.0\xspace}
\newcommand{\maeMzerofitMol}{0.096\xspace}

\newcommand{\maeMzerosyscvIL}{0.175\xspace}

\newcommand{\NparMone}{5{,}596\xspace}
\newcommand{\maeMonefitIL}{0.155\xspace}

\newcommand{\maeMonefitMol}{0.097\xspace}

\newcommand{\maeMonesyscvIL}{0.174\xspace}

\newcommand{\maeMoneilcvIL}{0.329\xspace}
\newcommand{\covMoneilcvIL}{62\xspace}

\newcommand{\maeMoneilcvcommonIL}{0.329\xspace}
\newcommand{\NparMtwo}{5{,}016\xspace}
\newcommand{\maeMtwofitIL}{0.207\xspace}

\newcommand{\maeMtwoilcvIL}{0.348\xspace}
\newcommand{\covMtwoilcvIL}{93\xspace}

\newcommand{\maeMtwoilcvcommonIL}{0.297\xspace}
\newcommand{\NparMthree}{4{,}931\xspace}
\newcommand{\maeMthreefitIL}{0.226\xspace}

\newcommand{\maeMthreefitMol}{0.100\xspace}

\newcommand{\maeMthreeilcvIL}{0.344\xspace}
\newcommand{\covMthreeilcvIL}{96\xspace}

\newcommand{\maeMthreeancvIL}{0.575\xspace}
\newcommand{\covMthreeancvIL}{78\xspace}

\newcommand{\maeMthreeilcvcommonIL}{0.306\xspace}
\newcommand{\NparMfour}{831\xspace}
\newcommand{\maeMfourfitIL}{0.268\xspace}

\newcommand{\maeMfourfitMol}{0.207\xspace}

\newcommand{\maeMfoursyscvIL}{0.272\xspace}

\newcommand{\maeMfourancvIL}{0.610\xspace}

\newcommand{\maeMfourmolcvIL}{0.302\xspace}
\newcommand{\covMfourmolcvIL}{92\xspace}

\newcommand{\mdapeMfourmolcvIL}{22.5\xspace}
\newcommand{\maeMfourmolcvMol}{0.288\xspace}
\newcommand{\covMfourmolcvMol}{99\xspace}

\newcommand{\maeMfourmolcvcommonIL}{0.296\xspace}
\newcommand{\maeMfourmolcvcommonMol}{0.279\xspace}
\newcommand{\NparMfive}{1{,}026\xspace}

\newcommand{\covMfivemolcvIL}{88\xspace}

\newcommand{\maeMfivemolcvcommonIL}{0.312\xspace}
\newcommand{\maeMfivemolcvcommonMol}{0.296\xspace}
\newcommand{\NparMsix}{946\xspace}

\newcommand{\maeMsixmolcvcommonIL}{0.304\xspace}
\newcommand{\maeMsixmolcvcommonMol}{0.301\xspace}

\newcommand{\maeBaselinemolcvIL}{1.246\xspace}
\newcommand{\maeBaselinemolcvMol}{0.713\xspace}
\newcommand{\NrowsUsed}{88{,}975\xspace}
\newcommand{\NrowsIL}{60{,}918\xspace}
\newcommand{\NmolCompounds}{909\xspace}
\newcommand{\NmolMulti}{883\xspace}

\newcommand{\NILs}{329\xspace}
\newcommand{\Nions}{208\xspace}
\newcommand{\Ncations}{153\xspace}
\newcommand{\Nanions}{55\xspace}
\newcommand{\NparILzero}{1{,}645\xspace}
\newcommand{\NparILone}{1{,}040\xspace}
\newcommand{\PctIL}{68\xspace}
\newcommand{\Tmin}{250\xspace}
\newcommand{\Tmax}{546\xspace}
\newcommand{\NgrpCat}{37\xspace}
\newcommand{\NgrpAn}{38\xspace}
\newcommand{\NgrpMsix}{86\xspace}

%% file: numbers_mix.tex
\newcommand{\mixMoneAfit}{0.164\xspace}
\newcommand{\mixMoneAcv}{0.372\xspace}

\newcommand{\mixMoneBcv}{0.339\xspace}

\newcommand{\mixMoneCcv}{0.337\xspace}

\newcommand{\mixMoneDcv}{0.356\xspace}

\newcommand{\mixMoneEcv}{0.359\xspace}

\newcommand{\mixMoneFcv}{0.321\xspace}

\newcommand{\mixMoneGfit}{0.155\xspace}
\newcommand{\mixMoneGcv}{0.329\xspace}

\newcommand{\mixMoneIfit}{0.156\xspace}
\newcommand{\mixMoneIcv}{0.327\xspace}

\newcommand{\mixMoneJfit}{0.156\xspace}
\newcommand{\mixMoneJcv}{0.328\xspace}

\newcommand{\mixMtwoAfit}{0.212\xspace}
\newcommand{\mixMtwoAcv}{0.321\xspace}

\newcommand{\mixMtwoGfit}{0.207\xspace}
\newcommand{\mixMtwoGcv}{0.323\xspace}

\newcommand{\mixMtwoIcv}{0.344\xspace}

\newcommand{\mixNoiseFit}{0.000\xspace}
\newcommand{\mixNoiseCV}{0.004\xspace}

%% file: numbers_w.tex
\newcommand{\neuNtab}{6{,}690\xspace}
\newcommand{\neuOrig}{0.134\xspace}
\newcommand{\neuGCtab}{0.250\xspace}
\newcommand{\neuGCtabN}{6{,}658\xspace}
\newcommand{\neuMtwoOnly}{0.115\xspace}
\newcommand{\neuFitMZero}{0.121\xspace}
\newcommand{\neuFitMOne}{0.126\xspace}
\newcommand{\neuFitMTwo}{0.125\xspace}
\newcommand{\neuFitMThree}{0.132\xspace}
\newcommand{\neuFitMFour}{0.189\xspace}
\newcommand{\neuFitMFive}{0.183\xspace}
\newcommand{\neuFitMSix}{0.182\xspace}
\newcommand{\neubOneGC}{0.313\xspace}

\newcommand{\neubOneMFour}{0.298\xspace}

\newcommand{\neubOneMFive}{0.296\xspace}

\newcommand{\neubOneMSix}{0.313\xspace}

\newcommand{\neubTwoGC}{0.510\xspace}

\newcommand{\neubTwoGCrmse}{1.106\xspace}
\newcommand{\neubTwoMFour}{0.263\xspace}

\newcommand{\neubTwoMFive}{0.273\xspace}

\newcommand{\neubTwoMSix}{0.280\xspace}

\newcommand{\wNeuMZerowOne}{0.153\xspace}

\newcommand{\wNeuMZerowTwo}{0.132\xspace}

\newcommand{\wNeuMOnewOne}{0.153\xspace}
\newcommand{\wILMOnewOne}{0.146\xspace}
\newcommand{\wNeuMOnewTwo}{0.136\xspace}
\newcommand{\wILMOnewTwo}{0.150\xspace}
\newcommand{\wNeuMOnewFour}{0.126\xspace}
\newcommand{\wILMOnewFour}{0.155\xspace}

\newcommand{\NneuRows}{28{,}057\xspace}
\newcommand{\NilRows}{60{,}918\xspace}

\newcommand{\rowRatio}{2.2\xspace}
\newcommand{\wNeutralShareFour}{65\xspace}
\newcommand{\wNeutralShareOne}{32\xspace}
\newcommand{\wNeutralShareTwo}{48\xspace}

\newcommand{\gcRows}{19{,}994\xspace}
\newcommand{\gcShareNeu}{71\xspace}

\newcommand{\NcomGC}{19{,}191\xspace}

%% file: numbers_vol.tex
\newcommand{\IonVolSlope}{1.585\xspace}
\newcommand{\IonVolIntercept}{- 4.6\xspace}
\newcommand{\NILdens}{1{,}995\xspace}
\newcommand{\IonVolMARD}{3.7\xspace}
\newcommand{\NILdensIDAC}{201\xspace}
\newcommand{\IonVolMARDidac}{3.0\xspace}
\newcommand{\IonVolAAD}{10.3\xspace}
\newcommand{\IonVolAADidac}{7.6\xspace}
\newcommand{\IonVolRsq}{0.992\xspace}
\newcommand{\IonVolRsqidac}{0.994\xspace}
\newcommand{\IonVolRange}{71 to 1307\xspace}

%% file: numbers_bhc.tex
\newcommand{\bhcNfits}{375\xspace}

\newcommand{\bhcHopsMedian}{7\xspace}
\newcommand{\bhcHopsMax}{108\xspace}

%% file: sections/abstract.tex
In this study, we introduce \texttt{openMOSCED}, an open-source Python package that predicts limiting activity
coefficients of neutral molecules and ionic liquids (ILs) from the SMILES of solute and solvent with a group-contribution
version of MOSCED. Limiting activity coefficients are among the most frequently measured thermodynamic properties of ILs, but
solubility-parameter models such as MOSCED have so far treated every IL as a pseudo-component with its own parameters,
which cannot be transferred to other combinations of the same ions. Here, we describe an IL as the sum of its ions.
Based on \NrowsUsed experimental limiting activity coefficients published alongside with this paper with \NmolCompounds molecular compounds and \NILs ILs,
we parameterize a sequence of models simultaneously for ILs and molecular compounds, including all universal constants:
ion parameters combined by a mixing rule, group contribution for cations and anions, and group contribution for the
molecular compounds. Weighting the data points with a molecular solvent four times in the fit gives the neutral systems
priority, so that the ion-parameter model describes the systems of the original MOSCED at least as well as the original
parameters (mean absolute error in $\ln\gamma^\infty$ of \neuFitMOne vs \neuOrig). A systematic comparison of mixing
rules shows that the acidity and basicity of an IL should be averaged with ion fractions and all other parameters with
volume fractions, which lowers the fit error of the ion-parameter model from \mixMoneAfit\ to \mixMoneGfit\ without
additional parameters. Our results show that ion parameters fit the IL data almost as well as pseudo-components
(\maeMonefitIL vs \maeMzerofitIL), that cation group contribution predicts unseen ILs with an error of \maeMtwoilcvIL,
and that the fully group-contribution model with \NparMfour parameters predicts unseen molecules in ILs with an error of
\maeMfourmolcvIL, compared with \maeBaselinemolcvIL for a solvent-mean reference. For neutral systems in which a
molecule is not part of the training set of GC-MOSCED, our models predict unseen molecules with about half of its error
(\neubTwoMFour vs \neubTwoGC). ILs with anions that are not represented in the training data remain the most difficult
case. \texttt{openMOSCED} contains all models and selects the most accurate applicable one for a given system.

%% file: sections/introduction.tex
The activity coefficient at infinite dilution, $\ginf$, describes the interaction of a single solute molecule with a
solvent, without any contact to other solute molecules. It is needed for solvent screening in extraction and extractive
distillation, for the estimation of Henry's constants and partition coefficients, and for the regression of excess
Gibbs energy models for phase equilibria \cite{Schreiber1971}. Measurements by gas--liquid chromatography, dilutor
techniques or ebulliometry are comparatively fast, and large data collections exist. However, the number of possible
solute--solvent pairs grows quadratically with the number of compounds. Models are therefore needed that describe the
measured systems and predict the unmeasured ones.

Solubility-parameter models are the oldest of these models. Regular-solution theory \cite{Scatchard1931,Hildebrand1950}
attributes the excess Gibbs energy to the difference of the cohesive energy densities of the components. It captures
only dispersion interactions, which always lead to positive deviations from Raoult's law. Hansen split the
solubility parameter into dispersion, polar and hydrogen-bonding parts \cite{Hansen2007}, but the hydrogen-bonding
term remains a single quantity that does not distinguish donors from acceptors. The \emph{Modified Separation of
Cohesive Energy Density} model (\mosced) of Thomas and Eckert \cite{Thomas1984} resolves this by describing each
compound with five parameters for dispersion ($\lambda$), induction ($q$), polarity ($\tau$), hydrogen-bond acidity
($\alpha$) and basicity ($\beta$). Since the association term is the product of an acidity and a basicity difference,
it can become negative. Hence, \mosced describes both the favourable solvation of an acid in a base and the unfavourable
solvation of an inert solute in a strongly self-associated solvent. The parameters were revised and extended by
Lazzaroni \emph{et al.} \cite{Lazzaroni2005}. Paluch and co-workers later revised the parameters of water
\cite{Dhakal2018Water}, extended \mosced to further compound classes \cite{Dhakal2018Diols}, and correlated the
\mosced parameters with the enthalpy of vaporization and the vapour pressure \cite{Wong2023}. In a comparison of eight
predictive models at 298.15\,K, \mosced was the most accurate model for molecular solvents \cite{Brouwer2019}.

Ionic liquids (ILs) are salts that are liquid near ambient temperature. Their negligible vapour pressure and the
possibility to tune their solvent properties by the choice of cation and anion have made them candidate solvents for
separations and reactions \cite{Plechkova2008,Hallett2011}, and $\ginf$ of organic solutes in ILs is one of the most
frequently measured thermodynamic properties of ILs. \mosced parameters were first regressed for 33
imidazolium-based ILs \cite{Dhakal2019IL,Dhakal2020IL} and were then extended to 66 further ILs with pyridinium, quinolinium,
pyrrolidinium, piperidinium, bicyclic, morpholinium, ammonium, phosphonium and sulfonium cations, regressed to 10,052
limiting activity coefficients \cite{Dhakal2020IL}. In these works, as in the earlier treatment of a few ILs
\cite{Lazzaroni2005}, every IL is a pseudo-component with its own five parameters. These parameters describe the
measured IL well, but they cannot be transferred to another combination of the same ions, although the number of possible
ILs exceeds the number of measured ones by orders of magnitude. In the comparison of Brouwer and Schuur, all predictive
models tested had large errors for ILs (average relative deviations of 65\,\% for the best model), and the authors
suggested a \mosced model for ILs as a potential route to higher accuracy \cite{Brouwer2019}.

The established alternatives all have limitations for ILs. Group-contribution methods of the UNIFAC family
\cite{Fredenslund1975,Hansen1991,Weidlich1987}, including the UNIFAC-IL parameterization \cite{Lei2009}, predict
$\ginf$ from the functional groups of the components, but they need a large number of group--group interaction
parameters, and every new cation core or anion requires new interaction parameters. Models based on quantum chemistry,
such as COSMO-RS \cite{Klamt1995} and COSMO-SAC \cite{Lin2002}, need no binary parameters and have been applied
to ILs \cite{Eike2004,Mueller2023Electrostatics}. However, they require quantum-chemical calculations for every species and
can deviate systematically from experiment. We published an open-source implementation of COSMO-RS,
openCOSMO-RS \cite{Gerlach2022}, which has since been extended by improved dispersion terms
\cite{Mueller2025Dispersion1,Mueller2025Dispersion2}, the prediction of solvation free energies in any solvent
\cite{Mueller2025Solvation} and an equation of state \cite{Mueller2026EoS}, and which has been applied to solid--liquid
equilibria of eutectic systems \cite{Mueller2026SLE}. For electrolytes, the COSMO-RS-ES model
\cite{Mueller2018COSMORSES,Mueller2019COSMORSES,Mueller2020COSMORSES,Mueller2024CsNO3}, the solvation of ionic solutes in
neutral solvents \cite{Mueller2020IonicSolutes} and an electrolyte equation of state based on openCOSMO-RS
\cite{Mueller2026ElectrolyteEoS} were developed. Machine-learning models trained on large $\ginf$ collections
\cite{Jirasek2020,sanchez2022graph,Winter2022,sanchez2023gibbs} reach high accuracy, but their predictions are difficult
to interpret physically. Within \mosced, the group-contribution method GC-MOSCED of Dhakal \emph{et al.}
\cite{Dhakal2018GC} predicts the parameters of molecular compounds from their structure.

In this work, we introduce \om, an open-source group-contribution \mosced for neutral molecules and ILs. It takes
the SMILES or names of solute and solvent and the temperature and returns $\ginf$ together with the model used. The key idea is to
treat an IL as the sum of its ions. To do so, we compiled and reviewed a collection of 95,127 experimental $\ginf$
values, of which \NrowsUsed with \NILs ILs are used in the fits, and developed a sequence of models, which we parameterized simultaneously for ILs and molecular
compounds. Each step makes the model more predictive: (i) the IL as a pseudo-component (the established approach, which
serves as the reference); (ii) ion parameters that are combined into IL parameters with a mixing rule, for which we
compare several rules systematically; (iii) group contribution for cations and anions, so that ILs with ions that were
never measured can be predicted; and (iv) group contribution also for the molecular compounds, which makes the model fully
predictive. We validate all models by cross-validation in which solute--solvent pairs, ILs, anions or molecules are held
out, and compare them with the original \mosced and, for neutral molecules, with GC-MOSCED. The fitted parameters of all
models are part of \om.

%% file: sections/model.tex
\subsection{MOSCED}\label{sec:mosced}

In \mosced, the limiting activity coefficient of a solute 2 in a solvent 1 is \cite{Thomas1984,Lazzaroni2005}
\begin{equation}
  \lng_2 = \frac{v_2}{RT}\left[(\lambda_1-\lambda_2)^2
  + \frac{q_1^2 q_2^2\,(\tau_1^T-\tau_2^T)^2}{\psi_1}
  + \frac{(\alpha_1^T-\alpha_2^T)(\beta_1^T-\beta_2^T)}{\xi_1}\right] + d_{12},
  \label{eq:mosced}
\end{equation}
with the molar volume $v_i$ and the temperature-scaled parameters
\begin{equation}
  \tau_i^T = \tau_i\left(\frac{T_\mathrm{ref}}{T}\right)^{e_\tau},\qquad
  \alpha_i^T = \alpha_i\left(\frac{T_\mathrm{ref}}{T}\right)^{e_\alpha},\qquad
  \beta_i^T = \beta_i\left(\frac{T_\mathrm{ref}}{T}\right)^{e_\beta},
\end{equation}
$T_\mathrm{ref}=293$\,K. The asymmetry factors of the solvent are
\begin{align}
  \mathrm{POL} &= q_1^4\left[c_1 - c_1 \exp\!\left(-c_2 (\tau_1^T)^3\right)\right] + 1,\\
  \psi_1 &= \mathrm{POL} + c_3\,\alpha_1^T\beta_1^T,\\
  \xi_1 &= c_4\,(\mathrm{POL}-1) + \left[1 + c_5 - c_5\exp\!\left(-c_6(\alpha_1^T\beta_1^T)^{1.5}\right)\right]^{(T_\mathrm{ref}/T)^2},
\end{align}
and the combinatorial term is a Flory--Huggins expression with an exponent that depends on the polarity and
association of the solute,
\begin{equation}
  d_{12} = \ln\left(\frac{v_2}{v_1}\right)^{a} + 1 - \left(\frac{v_2}{v_1}\right)^{a},\qquad
  a = c_7 - c_8\left[(\tau_2^T)^2 + \alpha_2^T\beta_2^T\right].
\end{equation}
In the original model \cite{Lazzaroni2005}, $c_1,\dots,c_8 = 1.15,\ 0.002337,\ 0.002629,\ 0.68,\ 2.4,\ 0.002687,\
0.953,\ 0.002314$ and $e_\tau, e_\alpha, e_\beta = 0.4,\ 0.8,\ 0.8$. In this work, we refit these eleven universal constants
together with the component parameters, separately for every model. Since $\alpha$ and $\beta$ enter
\autoref{eq:mosced} and all auxiliary
functions only as products $\alpha^T\beta^T$ or $(\alpha_1^T-\alpha_2^T)(\beta_1^T-\beta_2^T)$, only the sum
$e_\alpha+e_\beta$ is identifiable; the fitted values of $e_\alpha$ and $e_\beta$ are therefore equal.

Since ILs have no measurable vapour pressure, they only appear as solvents in the data, and only the solvent-side
parameters of an IL are needed. The models described in the following differ only in how the five parameters of the ILs
and of the molecular compounds are obtained (see \autoref{tab:models}).

\begin{table}[tb]
\centering
\caption{Models of this work. Most figures of the main text show \Mo0--\Mo4; the errors of all models are
given in \autoref{tab:overview} and in the Supporting Information. Parameter counts include the eleven universal constants.}
\label{tab:models}
\small
\begin{tabular}{@{}p{0.07\textwidth}p{0.29\textwidth}p{0.29\textwidth}rp{0.17\textwidth}@{}}
\toprule
Model & ILs & Molecular compounds & Parameters & Predicts \\
\midrule
\Mo0 & one pseudo-component per IL & own parameters & \NparMzero & measured ILs \\
\Mo1 & ion parameters, mixing rule & own parameters & \NparMone & new ion pairs \\
\Mo2 & cation groups, anion parameters & own parameters & \NparMtwo & new cations \\
\Mo3 & cation and anion groups & own parameters & \NparMthree & new cations and anions \\
\Mo4 & as \Mo3 & atom-type groups (nC\,$>$\,1) & \NparMfour & new molecules \\
\Mo5 & as \Mo3 & UNIFAC subgroups (nC\,$>$\,1) & \NparMfive & new molecules \\
\Mo6 & as \Mo3 & merged UNIFAC groups (nC\,$>$\,1) & \NparMsix & new molecules \\
\bottomrule
\end{tabular}
\end{table}

\textbf{ILs as pseudo-components (\Mo0)}

The reference model \Mo0 is the established approach \cite{Lazzaroni2005,Dhakal2019IL,Dhakal2020IL}: every IL is a
component with its own $\lambda,\tau,q,\alpha,\beta$ and with the molar volume of the salt.

\textbf{ILs from ion parameters (\Mo1)}\label{sec:ionmodel}

In \Mo1, every ion $i$ has its own five parameters $p_i$, and the parameters of an IL with stoichiometric
coefficients $n_i$ are obtained from them with a mixing rule, $p_\mathrm{IL}=\sum_i w_i\,p_i$, where the weights
$w_i$ may differ from parameter to parameter. The molar volume of the IL is the sum of the ion volumes,
$v_\mathrm{IL}=\sum_i n_i v_i$. The choice of the weights is not obvious, and we investigated it systematically
(see \autoref{sec:mixing}). All models of this work use the volume fraction
$\phi_i = n_i v_i/\sum_j n_j v_j$ for the dispersion, polarity and induction parameters $\lambda$, $\tau$ and $q$,
and the ion fraction $x_i = n_i/\sum_j n_j$ for the hydrogen-bond acidity and basicity $\alpha$ and $\beta$.

\textbf{Group contribution for ions (\Mo2, \Mo3)}\label{sec:gcions}

\Mo1 can predict a new combination of known ions, but not an IL with an ion that has never been measured. In \Mo2
and \Mo3, we therefore build the ions from groups. Every heavy atom of an ion is assigned an atom type defined by its
element, aromaticity, number of attached hydrogens, formal charge, whether it is bonded to the charged atom, and
whether it is in a ring. Because these types depend on where the charge is placed, we type every ion in a canonical
resonance structure: of the resonance structures generated by RDKit \cite{RDKit}, we keep those with the fewest charged
atoms, of these those with the most aromatic atoms, and of these the first by canonical SMILES. Otherwise, the same
imidazolium cation would be typed differently depending on which nitrogen atom carries the charge in its SMILES, as
both forms occur in the literature data. Atom types used by fewer than three ions are replaced by a coarser type (element, aromaticity,
charge and adjacency) and, if that is still rare, by the element and charge. This gives \NgrpCat cation groups for \Ncations
cations and \NgrpAn anion groups for \Nanions anions (Supporting Information). The ion parameters follow the
molar-attraction form of Small \cite{Small1953},
\begin{equation}
  p_\mathrm{ion} = \frac{\sum_g n_g F_{g,p}}{v_\mathrm{ion}},\qquad p\in\{\lambda,\tau,\alpha,\beta\},
  \label{eq:gc}
\end{equation}
with group contributions $F_{g,p}\ge 0$ and the number $n_g$ of groups $g$ in the ion. The induction parameter $q$ is
bounded and is calculated with a logistic transform of the group-averaged contribution,
$q = q_\mathrm{min} + (q_\mathrm{max}-q_\mathrm{min})\,\sigma\!\left(\sum_g n_g Q_g/\sum_g n_g\right)$.
In \Mo2 only the cations are built from groups and the anions keep their own parameters; in \Mo3 both are built from
groups. The ion parameters are then mixed into IL parameters as in \Mo1. Atom- and fragment-based descriptions of
this kind have also been used for other properties of liquids, for example the relative static permittivity
\cite{Mueller2024Permittivity,Mueller2026CRAFT}.

\textbf{Group contribution for molecules (\Mo4--\Mo6)}

In \Mo0--\Mo3, every molecular compound (solute or molecular solvent) has its own parameters, and the model cannot
predict a molecule that has not been measured. In \Mo4--\Mo6, all molecules with more than one carbon atom are built
from groups with \autoref{eq:gc}, while the 26 molecules with at most one carbon atom, such as
water, methanol, the chloromethanes or carbon disulfide, keep their own parameters. We compared three group
definitions. \Mo4 uses atom types analogous to those of the ions, extended by a short environment code: carbonyl and nitrile carbon,
carbon bonded to a heteroatom, oxygen and nitrogen bonded to a carbonyl or an aromatic carbon, halogens on an aromatic carbon,
and sulfoxide or sulfone sulfur. \Mo5 uses the classical UNIFAC subgroups
\cite{Fredenslund1975,Hansen1991}, assigned greedily from the largest and most specific subgroup to the smallest (a
more flexible heuristic algorithm for the fragmentation into UNIFAC groups was published previously
\cite{Mueller2019Fragmentation}), with
\Mo4 atom types for the atoms not covered by any subgroup. \Mo6 is \Mo5 with subgroups that occur in only one or two
molecules merged into their UNIFAC main group (for instance all pyridine subgroups into one pyridine group, and
CH$_3$CN into CH$_2$CN) or, for whole-molecule subgroups such as DMSO or NMP, replaced by their smaller subgroups.
\Mo6 describes the \NmolMulti molecules with more than one carbon atom with \NgrpMsix groups. The ILs are described as in
\Mo3.

\subsection{Molar volumes}\label{sec:volumes}

We calculate the molar volumes of molecules with the volume increments of Bouteloup and Mathieu \cite{Mathieu2016}.
These increments do not cover many ions (for instance anions containing boron or phosphorus in uncommon valences, or
bare halides), and ions pack more densely in an IL than molecules in a molecular liquid. We therefore assign every ion a
van der Waals volume $V_\mathrm{vdW}$ from atom and bond increments \cite{Zhao2003,Bondi1964} and convert it into a liquid
molar volume with a linear relation, $v_\mathrm{ion} = \IonVolSlope\,V_\mathrm{vdW} \IonVolIntercept$\,cm$^3$\,mol$^{-1}$
($V_\mathrm{vdW}$ in cm$^3$\,mol$^{-1}$). The IL volume is the sum of the ion volumes (\autoref{sec:ionmodel}).
We fitted the two coefficients by least squares to the molar volumes of ILs from the density database of
Paduszy\'nski \cite{Paduszynski2019}, which correlates the experimental densities of every IL over temperature and
pressure. We used the reference molar volumes at 298.15\,K and 0.1\,MPa of the \NILdens ILs that Paduszy\'nski accepted
for modelling, which range from \IonVolRange\,cm$^3$\,mol$^{-1}$. In a ten-fold cross-validation over these ILs, the
relation reproduces their molar volumes with an average absolute deviation (AAD) of \IonVolAAD\,cm$^3$\,mol$^{-1}$ and a
mean absolute relative deviation of \IonVolMARD\,\%. The coefficient of determination of the cross-validated
predictions is $R^2 = \IonVolRsq$. For the \NILdensIDAC ILs of our data set that are contained in the database, the AAD
is \IonVolAADidac\,cm$^3$\,mol$^{-1}$ (\IonVolMARDidac\,\%, $R^2 = \IonVolRsqidac$). The only molecule of our data set for
which the Bouteloup increments give an unphysical volume is methane (0.4\,cm$^3$\,mol$^{-1}$, below its van der Waals
volume). For methane we use instead its van der Waals volume with a linear relation fitted to the Bouteloup volumes of the
other molecules, which gives 34.4\,cm$^3$\,mol$^{-1}$.

%% file: sections/methods.tex
\subsection{Data}\label{sec:data}

The data set was collected from the scientific literature. For every data point, we recorded the solute, the solvent,
the temperature, the value of $\ginf$, the original reference and, where available, the experimental technique. The data
were then reviewed in three consecutive steps, each of which went back to the original sources: (i) a first review by the
authors; (ii) an independent review by the participants of a hackathon organized for this purpose (Datathon, Max Planck
Institute for Dynamics of Complex Technical Systems, 17.01.2025; the participants are listed in the Acknowledgements); and
(iii) a final review by the authors, in which we checked the corrections proposed in step (ii) against the original
publications. All steps focused on detecting and correcting errors, such as transcription errors, wrong units, confusion
of $\ginf$ and $\lng$, wrongly assigned compounds or temperatures, and duplicate entries, and on standardizing the
information, for instance by identifying all compounds by SMILES. In two further reviews, we first traced the largest
deviations of the fitted models back to the original publications and then compared all 660 publications with the data
set entry by entry. In these reviews, 2,356 entries from 159 publications were corrected (values transcribed wrongly,
reported in a different notation or taken from an intermediate instead of the final result, wrongly assigned ILs,
solutes or solvents, reversed roles of solute and solvent, temperatures and experimental methods), and missing
entries were added.

The final data set contains 95,127 entries from 660 publications. Of these, 6,095 entries are kept but not used in the
fits: 2,967 repeat a measurement that is contained in another entry or are not independent measurements (copies within
or across publications, values for a single column loading or run where the publication reports a final value, and
values quoted from other work or from critical evaluations), 625 refer to a liquid-crystalline phase of the solvent or
to an IL with dissolved AgBF$_4$, and 2,503 agree with the publication but are physically implausible or contradicted by
independent measurements of other laboratories. Of the remaining 89,032 entries, we removed those with temperatures
outside 200--550\,K or with $\lng$ outside $(-6, 16)$ as implausible, which leaves \NrowsUsed data points for the fits.

Every
species in the data set is identified by its standard InChI \cite{Heller2013}, computed from the SMILES \cite{Weininger1988} with RDKit
\cite{RDKit}, so that different SMILES of the same compound are merged; salts are split into their ions with their
stoichiometry. Since standard InChI does not merge all resonance forms of ions, we additionally compared all ions with the same
charge and formula with the package MoleculeResolver \cite{Mueller2025MR}, which checks resonance structures. The data cover \NmolCompounds molecular compounds (all solutes and the molecular solvents) and \NILs ILs, built from
\Nions ions (\Ncations cations and \Nanions anions); ILs occur only as solvents and account for \NrowsIL data points (\PctIL\,\%).
The temperatures range from \Tmin to \Tmax\,K. The complete data set, with the references, the documented corrections and the flags of the entries not used in the
fits, is provided in the Supporting Information.

\subsection{Parameterization}\label{sec:fit}

We fit every model to all data simultaneously, that is, the parameters of molecules, ions or groups and the eleven
universal constants. The objective function is
\begin{equation}
  L = \sum_{k} w_k\,h\!\left(\lng_{k,\mathrm{calc}} - \lng_{k,\mathrm{exp}}\right)
    + w \sum_{j}\sum_{p}\left(\frac{p_j - p_j^{(0)}}{s_p}\right)^2,
\end{equation}
with the Huber function $h$ \cite{Huber1964} (quadratic for absolute residuals up to 1 and linear beyond), which limits
the influence of erroneous data points, and the weight $w_k$ of data point $k$ (see below). The second term is a weak prior ($w=0.05$), which pulls the
parameters of every molecule and ion toward start values $p^{(0)}$ with scales $s_p = 3$ for $\lambda,\tau,\alpha,\beta$
and $0.1$ for $q$. It keeps the parameters of species with few data points physically reasonable. The start
values are the literature parameters \cite{Lazzaroni2005} for the 113 compounds of that table found in the data, and
estimates based on aromaticity and hydrogen-bond donors and acceptors otherwise. The bounds $\lambda,\tau,\alpha,\beta,
F_{g,p}\ge0$ and $0.8\le q\le 1.1$ are enforced by reparameterization (softplus and logistic transforms), and the
universal constants are kept positive by fitting their logarithms.

\paragraph{Weight of the molecular-solvent data.}\label{sec:weights}
The data points with an IL solvent outnumber those with a molecular solvent by a factor of \rowRatio (\NilRows vs \NneuRows
data points). Without weights, the many IL data points would dominate the universal constants, which the neutral systems
share with the ILs. We therefore weight the data points with a molecular solvent with $w_k=4$ and those with an IL
solvent with $w_k=1$. The factor of 4 combines two steps: a factor of 2 gives both subsets a similar total weight (the share of the
molecular data in the total weight rises from \wNeutralShareOne\,\% to \wNeutralShareTwo\,\%), and a further factor of 2
gives priority to the neutral systems, for which \mosced was originally developed (\wNeutralShareFour\,\% of the total weight). With weight 2, the
ion-parameter model \Mo1 already describes the systems of the original \mosced table (\autoref{sec:neutral}) with the accuracy of
the original parameters (\wNeuMOnewTwo against \neuOrig; \wNeuMOnewOne with weight 1), and with weight 4 it is more accurate
than the original parameters (\wNeuMOnewFour). In turn, the error for the ILs increases (\wILMOnewOne, \wILMOnewTwo and \wILMOnewFour for the weights 1, 2
and 4). We did not test weights above 4. The results with weights 1 and 2 (fit, cross-validation, mixing rules) are given
in Section~S2 of the Supporting Information; most conclusions do not depend on the weight. The exception is the comparison of the molecular group definitions, for which
\Mo5 is more accurate than \Mo4 without the weight.

All models are implemented in PyTorch \cite{Paszke2019} in double precision. The objective function is minimized with
L-BFGS \cite{Liu1989} using a strong-Wolfe line search and exact gradients, in blocks of 2,000 iterations
until the objective decreases by less than a relative $5\times10^{-5}$ within a block. In the cross-validation, \Mo1 (and \Mo0) start from the start values above, and every further model is
warm-started from the next simpler model on the same training data (\Mo2 from \Mo1, \Mo3 from \Mo2, and so on); for the unseen
anions the chain starts with \Mo3, and for the unseen molecules \Mo4 and \Mo5 start from the start values and \Mo6 follows \Mo5.
The fits to all data are warm-started from converged fits of the same model to an earlier version of the data set. Group
contributions are initialized by a non-negative least-squares fit to the species parameters of the preceding model.
Since the warm starts of the cross-validation always use a fit to the same training data, no information from held-out data
enters a cross-validation fit.

The objective function is not convex, and the criterion above often stops L-BFGS during a slow descent or in a poor
local minimum. We therefore refined all fits except those to the neutral data alone by monotonic basin hopping
\cite{Wales1997}. In each hop, all parameters in their unconstrained form were perturbed by Gaussian noise with a
standard deviation of 0.1 to 0.3 (0.05 for the logarithms of the universal constants), re-converged with L-BFGS until a
block of 2,000 iterations lowered the objective by less than a relative $10^{-6}$, and accepted only if the objective was
lower than the best so far. We continued the hops for all \bhcNfits fits that involve ions until five consecutive hops
each lowered the best objective by less than a relative $10^{-5}$, which took a median of \bhcHopsMedian and at most
\bhcHopsMax hops, and finally converged the best minimum of every fit with L-BFGS to a relative $10^{-6}$ per block. Where the same model was fitted to the same
data along two paths, as for the ion-fraction rule of the mixing-rule study and the main \Mo1 and \Mo2, we use the lower
of the two minima. For \Mo2, these minima differ by 2.4\,\% in the objective function, although both runs met the
criterion above.

\subsection{Validation}\label{sec:validation}

We assess the models by their mean absolute error in $\lng$ (MAE), separately for data points with an IL solvent
(IL rows) and with a molecular solvent (molecular rows), in five schemes:
\begin{itemize}
  \item \emph{Fit}: all data are used for fitting and evaluation.
  \item \emph{Unseen systems}: five-fold cross-validation in which all data points of a solute--solvent pair (all
  temperatures) are held out together. This measures the prediction of a new combination of known compounds.
  \item \emph{Unseen ILs}: five-fold cross-validation over the ILs; all data points of the held-out ILs are predicted,
  the molecular data are always used for fitting.
  \item \emph{Unseen anions}: five-fold cross-validation over the anions; all ILs containing a held-out anion are
  predicted.
  \item \emph{Unseen molecules}: five-fold cross-validation over the \NmolMulti molecules with more than one carbon atom;
  a data point is held out if its solute or its molecular solvent is held out. This is stricter than holding out
  solutes only, because a held-out molecule is unknown on both sides.
\end{itemize}
A held-out data point can only be predicted if the model has parameters for everything it needs: \Mo0 never predicts
an unseen IL; \Mo1 needs both ions in the training data; \Mo2 needs the anion and all cation groups; \Mo3--\Mo6
need all ion groups; and \Mo4--\Mo6 need all groups of a held-out molecule. The share of held-out data points that
can be predicted (coverage) is reported together with the MAE. For a fair comparison between models, we also
report the errors for the data points that all compared models can predict.

To judge which differences between models are meaningful, we estimated the optimization noise. For this, we fitted
\Mo1 a second time with L-BFGS blocks of 1,000 instead of 2,000 iterations (variant N in \autoref{sec:mixing}), which
leads to other minima. The two runs differ by \mixNoiseFit\ in the fit MAE and by \mixNoiseCV\ in the unseen-IL MAE,
and we compare all other differences with this optimization noise. On all data, the second run reaches a minimum
0.02\,\% above that of the first, so the final \Mo1 uses the first.

\subsection{Classification of the input in \om}\label{sec:classification}

\om takes SMILES of the solute and of the solvent; an IL is given as the dot-separated SMILES of its ions, with a
repeated ion for stoichiometric coefficients above one. Instead of a SMILES, the user can also give the name of a
compound. An input that cannot be read as a SMILES, or that contains a space, is taken as a name and resolved to a
SMILES with our package MoleculeResolver \cite{Mueller2025MR} (function \texttt{find\_single\_molecule\_crosschecked}),
which queries public databases and name parsers such as PubChem and OPSIN and cross-checks their results. This step
needs internet access, and the name of an IL gives the SMILES of its ions. Full names work best; abbreviations such as
[BMIM][BF$_4$] are usually not found. \om returns the SMILES it used, so that the user can check them. Whether an input
is a neutral molecule or an IL is then decided with MoleculeResolver as well (function
\texttt{get\_structure\_type\_from\_SMILES}), which needs no web service for this task. It splits the SMILES at the dots, parses every fragment with RDKit, and classifies the input by
the formal charges of the fragments:
\begin{itemize}
  \item all fragments uncharged and a single fragment: \emph{neutral molecule};
  \item all fragments charged and a total charge of zero: a \emph{salt}, which is an \emph{ionic liquid} if all cations
  consist of carbon and non-metals only (H, B, C, N, O, F, Si, P, S, Cl, As, Se, Br, Te, I, with at least one carbon atom);
  the anions are not checked, so that, for example, tetrachloroferrate is accepted;
  \item all other salts, for instance with a metal cation, charged species (net charge not zero) and mixtures
  (several neutral fragments, or neutral fragments with ions) are rejected, as are inputs that cannot be parsed.
\end{itemize}
Dications and salts with several identical ions are therefore ionic liquids as well if the charges add up to zero.
ILs are accepted as solvents only, because the models describe the solvent side of an IL. After this classification,
every species is identified by its standard InChI, and the resonance forms and stereoisomers that were merged in the
fit (\autoref{sec:data}) are mapped to the same parameters.

%% file: sections/mixing.tex
An ion-based model needs a rule that turns the parameters of the ions into the parameters of the IL. The five
\mosced parameters have different physical meanings. The dispersion, polarity and induction terms of \mosced are
energy densities, that is, energies per volume, and for these the mixed-solvent rule of regular-solution theory
\cite{Scatchard1931,Hildebrand1950} uses the volume fraction as weight. The acidity $\alpha$ and basicity $\beta$, in
contrast, describe the strength of hydrogen-bonding sites rather than an energy per volume. A small, strongly basic
anion such as chloride carries its basicity in a small volume, which a volume fraction would dilute in proportion to the
volume of a large cation. Neither argument is conclusive for ILs, in which the Coulomb network of the two ions has no
counterpart in molecular mixtures. We therefore determined the weights empirically.

\paragraph{Rules compared.}
With $\phi_i = n_i v_i/\sum_j n_j v_j$ (volume fraction), $x_i = n_i/\sum_j n_j$ (ion fraction) and
$\theta_i = n_i v_i^{2/3}/\sum_j n_j v_j^{2/3}$ (surface fraction), we applied the following rules to the parameters
$p\in\{\lambda,\tau,q,\alpha,\beta\}$ individually:
\begin{itemize}
  \item \emph{Linear rules}: $p_\mathrm{IL}=\sum_i w_i p_i$ with $w_i=\phi_i$, $x_i$ or $\theta_i$.
  \item \emph{Quadratic mean}: $p_\mathrm{IL}=\left(\sum_i \phi_i p_i^2\right)^{1/2}$, which corresponds to additive
  energy densities $p^2$.
  \item \emph{Roles}: $\alpha_\mathrm{IL}$ from the cations only and $\beta_\mathrm{IL}$ from the anions only, each
  volume-weighted within its ion type and without dilution by the other ion. This corresponds to the assumption that
  cations act only as hydrogen-bond donors and anions only as acceptors.
\end{itemize}
In total, we tested ten combinations (A--G, I, J and N in \autoref{tab:mixing}). Rule A uses volume fractions for all
parameters and serves as the baseline; the rules B to J change all, several or individual parameters.

\paragraph{Design of the study.}
We compared the rules with the ion-parameter model \Mo1, which has the largest freedom in the ion parameters and
thus shows the effect of the rule most clearly. For every rule, the model was fitted to all data with the neutral
weight of 4 (\autoref{sec:fit}), and the unseen-IL cross-validation of \autoref{sec:validation} was run. All fits use the same
convergence criterion and the same basin hopping (see \autoref{sec:fit}), so that the differences are caused by the rule
only. The fit to all data starts from a converged fit of \Mo1 to an earlier version of the data set, and every
cross-validation fold starts from the start values, so that no held-out data enter. For all rules, the unseen-IL
cross-validation predicts the same \covMoneilcvIL\,\% of the held-out IL data.

Variant N repeats G with L-BFGS blocks of 1,000 instead of 2,000 iterations and gives the optimization noise
(\autoref{sec:validation}). Additionally, we tested the rules A, G and I with the cation-group model
\Mo2 to see whether the effect carries over to a model in which the cation parameters are constrained by groups. The
whole study was repeated without neutral weights (Supporting Information, Section~S2).

\input{tables/mixing}

\paragraph{Fit and prediction of unseen ILs.}
The largest effect is found for the fit. Using ion fractions for $\alpha$ and $\beta$ (G) lowers the fit MAE of the IL
data from \mixMoneAfit\ to \mixMoneGfit\ and the objective function by 7.9\,\% (from 3{,}777 to 3{,}479). The noise
control N reproduces the fit MAE of G within 0.001, so this change is far above the optimization noise. We find the
same gain without neutral weights (from 0.152 to 0.146, see Supporting Information) and for the cation-group model \Mo2
(from \mixMtwoAfit\ to \mixMtwoGfit). No other rule improves the fit to the same extent. All other rules that change all parameters or only $\alpha$ and $\beta$ (B--F) change the fit MAE by at most 0.004,
and combining G with other rules for $\lambda$, $\tau$ and $q$ (I, J) brings no further improvement (\mixMoneIfit\ and
\mixMoneJfit).

For unseen ILs, the picture is less clear. With \Mo1, the volume-fraction rule A has the highest error of all rules
(\mixMoneAcv). All rules that do not dilute the hydrogen-bonding parameters with the volume of the other ion lower it by
0.032 to 0.051: ion fractions for $\alpha$ and $\beta$ (G: \mixMoneGcv; I: \mixMoneIcv; J: \mixMoneJcv), ion fractions for
all parameters (B: \mixMoneBcv) and the role assignment of $\alpha$ to the cation and $\beta$ to the anion (F:
\mixMoneFcv). These gains are also found without neutral weights, where A has an error of 0.368 and B, F, G, I and J
between 0.332 and 0.347. The order of these five rules is the same for both weights, with F first and B last, but the
differences among them (up to 0.018) are only a few times larger than the optimization noise. Hence, the
cross-validation does not single out one of them. Physically, this result is plausible: an ion contributes its hydrogen-bonding sites as a unit, and a large
cation does not weaken the basicity of its anion in proportion to its volume. Surface fractions (C) and the quadratic
mean for $\lambda$ (D) or $\tau$ (E) lower the unseen-IL error with neutral weight 4 (\mixMoneCcv, \mixMoneDcv,
\mixMoneEcv), but hardly or not at all without it (0.366, 0.389 and 0.378 against 0.368 for A), and they hardly change
the fit. We do not consider them further.

For the cation-group model \Mo2, the rule does not improve the prediction of unseen ILs. Although G lowers the fit MAE,
the unseen-IL error is slightly higher than with volume fractions (\mixMtwoGcv\ against \mixMtwoAcv; I: \mixMtwoIcv), and
the same is found without neutral weights (0.323 against 0.318). In \Mo2, the cation parameters are sums of group
contributions, which already balance the contributions of cation and anion, so that the rule mainly shifts the fit.

Based on these results, we use rule G in all models of this work: volume fractions for $\lambda$, $\tau$ and $q$, and ion
fractions for $\alpha$ and $\beta$. It adds no parameters, gives the lowest fit error of the ion-based models and lowers
the error of \Mo1 for unseen ILs. The role assignment F predicts unseen ILs about as well, but it fits the data less
closely and rests on the stronger assumption that every cation is only a donor and every anion only an acceptor. For
\Mo2, we keep G for consistency, although A predicts unseen ILs slightly better; the difference (\mixMtwoAcv\ against
\mixMtwoGcv) is close to the optimization noise. The fits of G to all data in this study reached lower minima than the separate fits of the main \Mo1 and \Mo2 and are
therefore used as these models (see \autoref{sec:fit}); the unseen-IL error of G (\mixMoneGcv) agrees with that of the
main \Mo1 (\maeMoneilcvIL).

%% file: tables/mixing.tex
\begin{table}[tb]
\centering
\caption{Mixing rules from ion to IL parameters: fit and five-fold unseen-IL cross-validation (MAE and RMSE in $\lng$ of the IL data), with the same optimization settings and basin hopping for all rules. Rule G is used in this work. N repeats G with L-BFGS blocks of 1,000 instead of 2,000 iterations and shows the optimization noise.}
\label{tab:mixing}
\small
\begin{tabular}{@{}lllrrr@{}}
\toprule
Model & & Mixing rule & Fit MAE & CV MAE & CV RMSE \\
\midrule
\Mo1 & A & all volume fraction & 0.164 & 0.372 & 0.671 \\
\Mo1 & B & all ion (mole) fraction & 0.161 & 0.339 & 0.532 \\
\Mo1 & C & all surface fraction & 0.160 & 0.337 & 0.531 \\
\Mo1 & D & $\lambda$: quadratic mean & 0.165 & 0.356 & 0.589 \\
\Mo1 & E & $\tau$: quadratic mean & 0.164 & 0.359 & 0.597 \\
\Mo1 & F & $\alpha$ cation, $\beta$ anion & 0.163 & 0.321 & 0.518 \\
\Mo1 & G & $\alpha$, $\beta$: ion fraction & 0.155 & 0.329 & 0.552 \\
\Mo1 & I & $\alpha$, $\beta$ ion fraction + $\lambda$ quadratic mean & 0.156 & 0.327 & 0.563 \\
\Mo1 & J & $\alpha$, $\beta$ ion fraction + $\lambda$, $\tau$, $q$ surface fraction & 0.156 & 0.328 & 0.533 \\
\Mo1 & N & as G, L-BFGS blocks of 1,000 & 0.156 & 0.325 & 0.521 \\
\Mo2 & A & all volume fraction & 0.212 & 0.321 & 0.501 \\
\Mo2 & G & $\alpha$, $\beta$: ion fraction & 0.207 & 0.323 & 0.503 \\
\Mo2 & I & $\alpha$, $\beta$ ion fraction + $\lambda$ quadratic mean & 0.207 & 0.344 & 0.555 \\
\bottomrule
\end{tabular}
\end{table}

%% file: sections/results.tex
\subsection{\om fitted to all data}

\begin{figure}[tb]
  \centering
  \includegraphics[width=\textwidth]{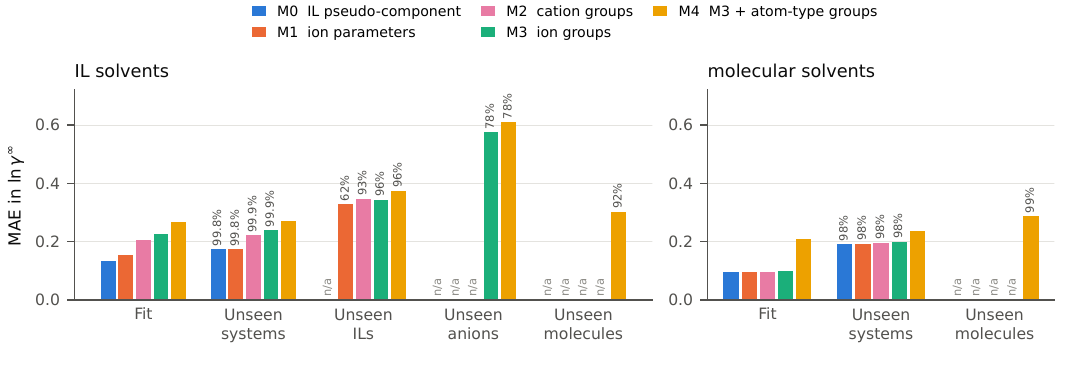}
  \caption{Mean absolute error in $\lng$ of the five main models for the fit and the four cross-validation schemes,
  for IL solvents (left) and molecular solvents (right). Labels above the bars: share of the held-out data points
  the model can predict, where below 100\,\%; n/a: the model cannot predict any held-out data point of this
  scheme.}
  \label{fig:mae}
\end{figure}

\autoref{tab:overview} and \autoref{fig:mae} summarize the errors of the five main models for the fit and the four
cross-validation schemes, all with the neutral weight of \autoref{sec:fit}; the corresponding values of all seven models are given in the Supporting Information. Each
step from \Mo0 to \Mo4 widens the range of systems that can be predicted and reduces the number of parameters, from
\NparMzero for \Mo0 to \NparMfour for \Mo4. The price is a larger error for the systems that the more specific models
already describe. Most of the reduction in parameters comes from the molecules: \Mo0--\Mo3 need five parameters for each
of the \NmolCompounds molecular compounds, whereas \Mo4 describes the \NmolMulti molecules with more than one carbon atom
by groups.

\input{tables/overview_main}

\begin{figure}[tb]
  \centering
  \includegraphics[width=\textwidth]{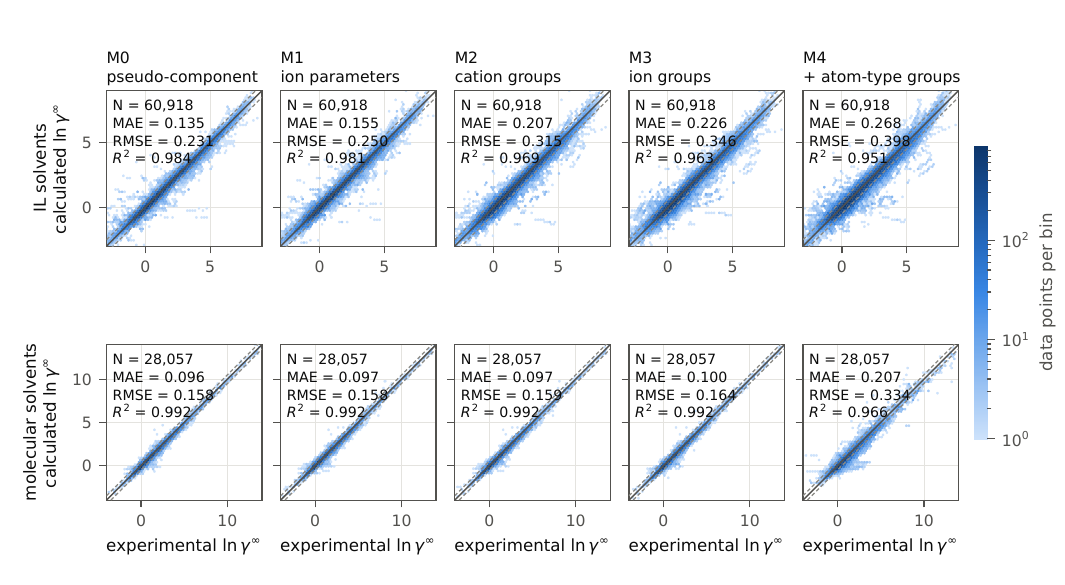}
  \caption{Calculated versus experimental $\lng$ of the five main models fitted to all data, for IL solvents (top)
  and molecular solvents (bottom). Colour: number of data points per hexagonal bin (logarithmic). Solid line:
  parity; dashed lines: $\pm0.5$ in $\lng$.}
  \label{fig:parity_fit}
\end{figure}

\autoref{fig:parity_fit} shows the parity plots of the five main models for all data. With IL pseudo-components, \Mo0
reproduces the IL data with an MAE of \maeMzerofitIL, which corresponds to a median absolute percentage error of
\mdapeMzerofitIL\,\% in $\ginf$. Describing the \NILs ILs by the parameters of their \Nions ions increases this error only
slightly, to \maeMonefitIL for \Mo1, while the error of the molecular data stays the same (\maeMonefitMol vs
\maeMzerofitMol). Hence, the ion parameters describe the data almost as well as one parameter set per IL, although they
need only \NparILone instead of \NparILzero IL parameters.

Group contribution for the cations raises the error of the IL data to \maeMtwofitIL (\Mo2), and group contribution for
the anions to \maeMthreefitIL (\Mo3), since the \Nions ions are now described by only \NgrpCat cation and \NgrpAn anion
groups. Group contribution for the molecules in \Mo4 mainly affects the molecular data, whose error increases from
\maeMthreefitMol to \maeMfourfitMol, whereas the IL data are less affected (\maeMfourfitIL). For unseen solute--solvent
pairs, the errors increase only moderately, from \maeMzerofitIL to \maeMzerosyscvIL for \Mo0 and from \maeMfourfitIL to
\maeMfoursyscvIL for \Mo4, and \Mo0 and \Mo1 become about equally accurate (\maeMonesyscvIL for \Mo1). The parameters are
therefore not over-fitted to individual solute--solvent pairs.

\subsection{Prediction of unseen ILs and anions}

\begin{figure}[tb]
  \centering
  \includegraphics[width=\textwidth]{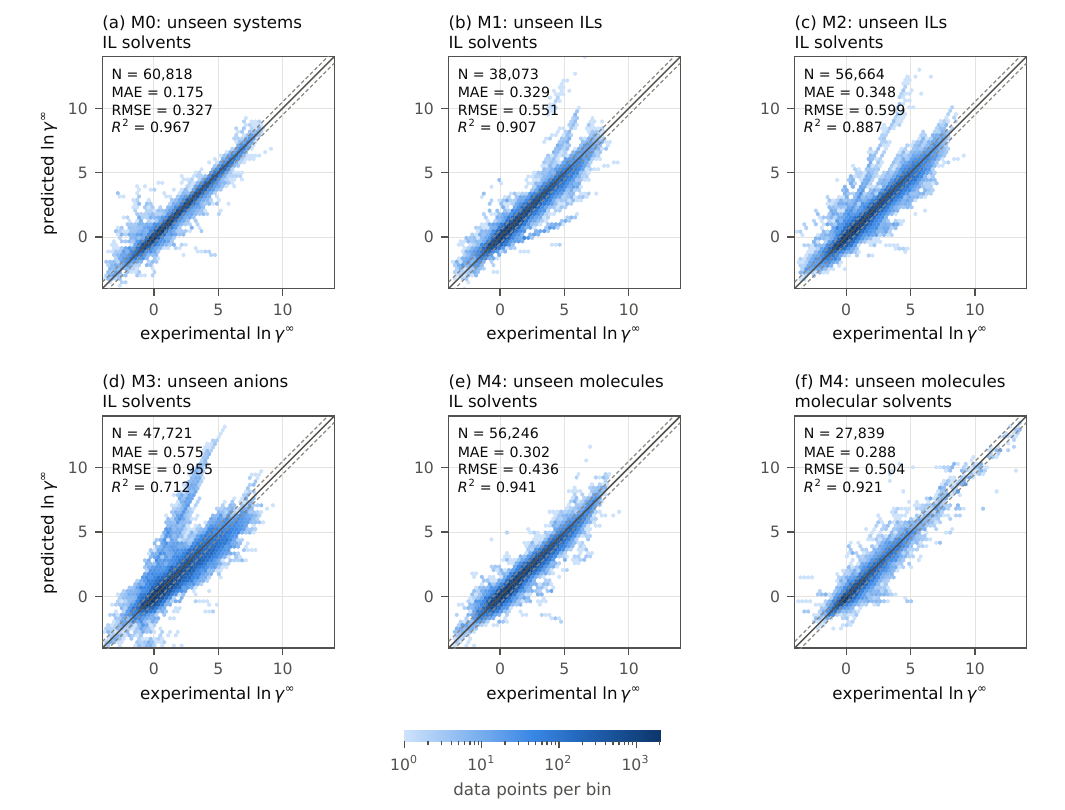}
  \caption{Predicted versus experimental $\lng$ in cross-validation: (a) \Mo0, unseen solute--solvent pairs;
  (b) \Mo1 and (c) \Mo2, unseen ILs; (d) \Mo3, ILs with an unseen anion; (e, f) \Mo4, unseen molecules in IL (e) and molecular
  (f) solvents. Only the held-out data points that the model can predict are shown.}
  \label{fig:parity_cv}
\end{figure}

The ion-based models can predict ILs that were not part of the fit (see \autoref{fig:parity_cv}b,c). \Mo1 can predict
an IL if its cation and its anion both occur in other ILs, which is the case for \covMoneilcvIL\,\% of the held-out IL
data, and predicts these with an MAE of \maeMoneilcvIL. With group contribution for the cations, \Mo2 predicts
\covMtwoilcvIL\,\% of the held-out IL data with an MAE of \maeMtwoilcvIL. On the data that all ion-based models can
predict, \Mo2 is more accurate than \Mo1 (\maeMtwoilcvcommonIL vs \maeMoneilcvcommonIL). The groups transfer information
between related cations, for example to an alkyl chain length that has not been measured with a given anion, and in this
way extend the coverage and lower the error. Building the anions from groups as well (\Mo3) extends the coverage to
\covMthreeilcvIL\,\% with an MAE of \maeMthreeilcvIL (\maeMthreeilcvcommonIL on the common data points). Group
contribution thus not only reduces the number of parameters but also predicts new ILs at least as well as ion
parameters fitted to every ion individually.

The most difficult task is the prediction of ILs with an anion that does not occur in any training IL (see
\autoref{fig:parity_cv}d). \Mo3 can predict \covMthreeancvIL\,\% of these data, with an MAE of \maeMthreeancvIL; the
remaining 22\,\% mostly (91\,\%) contain an anion atom type that no training anion has; most of the others contain a cation group
that occurs in the training data only together with the held-out anions. The error is dominated by a few anions whose
atom types occur in the training data only in chemically different anions. Tetracyanoborate (1,586 data points), whose
boron atom type is shared only with tetrafluoroborate and tetrabutylborate, has an error of 3.25 and alone contributes
19\,\% of the summed absolute error. Dicyanamide (7,092 data points) has an error of 0.55 and contributes another 14\,\%.
Nitrate (834 data points), tosylate (683) and tetrafluoroborate (3,337) have errors of 1.13, 1.39 and 0.77, whereas the
most frequent anion, bis(trifluoromethylsulfonyl)imide (21,903 data points), is predicted with an error of 0.35. These
results show the limit of an atom-type description of anions, which are small and chemically diverse: an anion group is
only transferable within a family of similar anions. Anions are also the most demanding species for first-principles
solvation models, for which dedicated curated reference data had to be compiled \cite{Mueller2025Anions}.

\subsection{Prediction of unseen molecules}\label{sec:molcv}

\Mo4 predicts molecules that were not part of the fit, both as solutes in ILs and as solutes or solvents in molecular
mixtures (see \autoref{fig:parity_cv}e,f). For the \covMfourmolcvIL\,\% of the held-out IL data that it can predict, the
MAE is \maeMfourmolcvIL, with a median absolute percentage error of \mdapeMfourmolcvIL\,\%. This is lower than the error
of \Mo2 for unseen ILs. For the molecular solvents, \Mo4 predicts \covMfourmolcvMol\,\% of the held-out data with an MAE
of \maeMfourmolcvMol. A simple reference that predicts the mean $\lng$ of all training solutes in the same solvent has
errors of \maeBaselinemolcvIL and \maeBaselinemolcvMol, respectively.

\begin{figure}[tb]
  \centering
  \includegraphics[width=\textwidth]{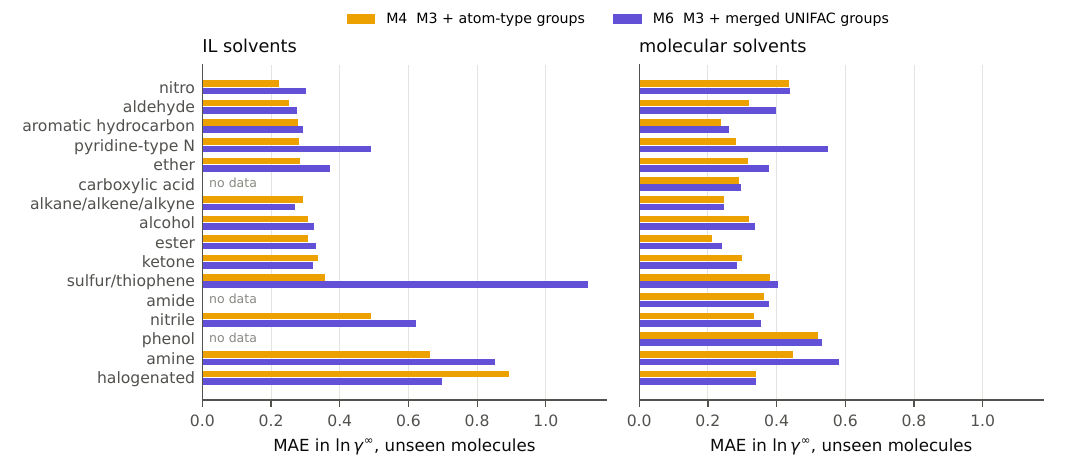}
  \caption{Mean absolute error in $\lng$ for unseen molecules by chemical family of the held-out molecule, for
  \Mo4 (atom-type groups) and \Mo6 (merged UNIFAC groups), in IL solvents (left) and molecular solvents (right).
  A molecule can belong to several families. Families with fewer than 50 predicted data points are not shown. All sulfur compounds measured in IL solvents are thiophenes.}
  \label{fig:families}
\end{figure}

Overall, the three molecular group definitions give similar errors (see Table~S1 of the Supporting Information). On the
data that all three can predict, the errors in ILs are \maeMfourmolcvcommonIL for \Mo4 (atom types),
\maeMfivemolcvcommonIL for \Mo5 (UNIFAC subgroups) and \maeMsixmolcvcommonIL for \Mo6 (merged UNIFAC groups), and those
in molecular solvents are \maeMfourmolcvcommonMol, \maeMfivemolcvcommonMol and \maeMsixmolcvcommonMol. The differences
lie in the coverage and in individual chemical families (\autoref{fig:families}). Many UNIFAC subgroups occur in only
one or two molecules, so that \Mo5 predicts only \covMfivemolcvIL\,\% of the held-out IL data and none of the nitriles,
pyridines or thiophenes in ILs. Merging these subgroups into their UNIFAC main groups (\Mo6) restores the coverage of
\Mo4, but the merged groups are then fitted to only a few molecules. As a consequence, unseen thiophenes in ILs are
predicted by \Mo6 with an error of 1.12, compared with 0.36 for \Mo4, whose sulfur atom types are shared with many other
compounds; for pyridines, the errors are 0.50 and 0.28. UNIFAC groups are advantageous for halogenated compounds (0.70
for \Mo6 and 0.76 for \Mo5 vs 0.89 for \Mo4), where the functional group and its neighbouring carbon atom form one group.
For amines, the opposite is found (0.85 for \Mo6 and 0.96 for \Mo5 vs 0.66 for \Mo4). With errors between 0.66 and 0.96,
amines and halogenated compounds are among the weakest families in ILs for all three group definitions, together with the
thiophenes for \Mo6. We use \Mo4 as the
fully predictive model in the main text, and \om selects it for molecules without data, because it has no uncovered
family, is at least as accurate as \Mo5 and \Mo6 on average with the neutral weight of this work, and its error stays below 0.7 for every family except the
halogenated compounds. For halogenated molecules, \Mo6 may be preferred.

\subsection{Comparison of the predictive models on the same data points}

\begin{figure}[tb]
  \centering
  \includegraphics[width=\textwidth]{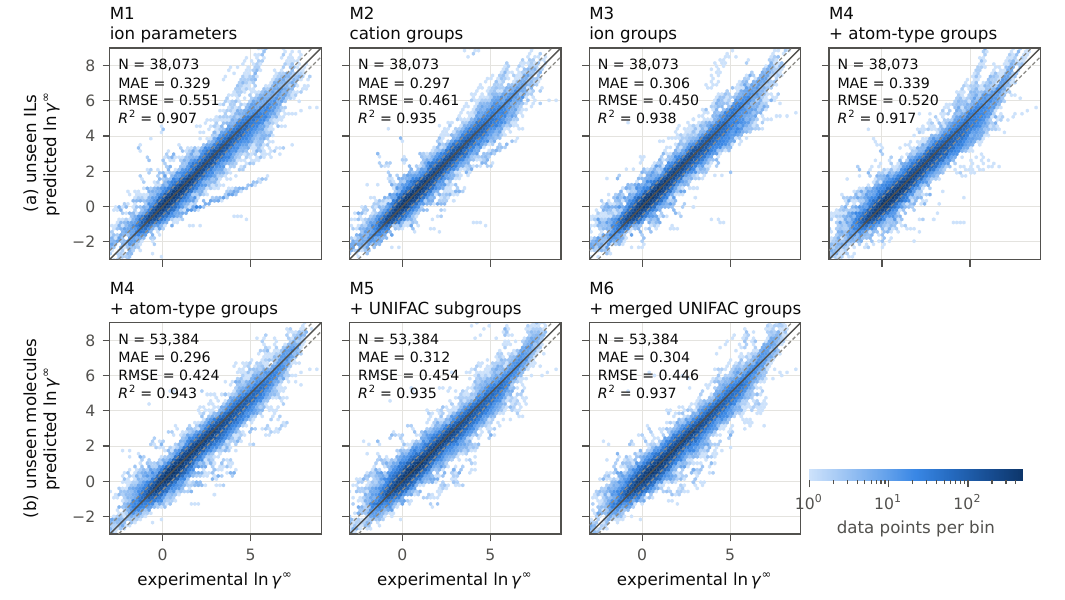}
  \caption{Predicted versus experimental $\lng$ in cross-validation for IL solvents, on the data points that all models
  of a row can predict. (a) Unseen ILs: \Mo1 (ion parameters), \Mo2 (cation groups), \Mo3 (cation and anion groups)
  and \Mo4 (plus molecule atom-type groups). (b) Unseen molecules: \Mo4 (atom-type groups), \Mo5 (UNIFAC subgroups)
  and \Mo6 (merged UNIFAC groups). Notation as in \autoref{fig:parity_fit}.}
  \label{fig:common}
\end{figure}

\autoref{fig:parity_cv} shows the most difficult task of each model, so that its panels differ both in the validation
scheme and in the share of data points that can be predicted. In \autoref{fig:common}, we therefore compare the
predictive models on identical data points. The upper row shows the unseen-IL cross-validation of \Mo1--\Mo4 on the
38{,}073 IL data points that all four can predict, and the lower row the unseen-molecule cross-validation on the
53{,}384 IL data points that \Mo4--\Mo6 can predict. Within a row, all models use the same splits.

For unseen ILs, the group models with individual molecular parameters are more accurate than the ion-parameter model:
the cation-group model \Mo2 has an MAE of 0.297 and \Mo3 of 0.306, compared with 0.329 for \Mo1 and 0.339 for \Mo4. The shares of data points within
$\pm0.5$ in $\lng$ are 83.8, 83.2, 82.4 and 79.4\,\%. The group models differ from \Mo1 mainly in the tails of the error
distribution. Their RMSE is lower by 0.090 (\Mo2, RMSE 0.461) and 0.101 (\Mo3, RMSE 0.450) than that of \Mo1 (0.551),
because fewer data points are predicted far off parity; in \autoref{fig:common}a, these appear as streaks. Each streak
belongs to one held-out IL with an ion that occurs in only one or two other ILs of the data set. The parameters of
such an ion are determined by these few data points, and all solutes of the held-out IL are then shifted by a similar
amount. For \Mo1, the largest cases are choline bis(trifluoromethylsulfonyl)imide with a mean deviation of $-1.55$
(choline occurs in only one other IL with 18 data points) and the protic IL 1-methylimidazolium nitrate with $+3.9$.
The eleven ILs with a mean deviation larger than 1 cause 15\,\% of the absolute error of \Mo1. The groups of an ion
are usually shared with many other ions, which removes most of these streaks. The remaining streaks of \Mo2 come
from cation families that are themselves rare, for example the two tris(diethylamino)cyclopropenium ILs with mean
deviations of $+3.9$ (dicyanamide) and $+1.9$ (bis(trifluoromethylsulfonyl)imide). Group contribution for the molecules (\Mo4)
increases the MAE on these data points by 0.033 compared with \Mo3, because the solutes are then also described by
groups. The difference between \Mo2 and \Mo3 (0.009) is only two to three times the optimization noise of \mixNoiseCV (see
\autoref{sec:validation}), whereas \Mo1 and \Mo4 are clearly less accurate than both.

For unseen molecules, the three group definitions are about equally accurate on the common data points: \Mo4 has an MAE of
0.296 (RMSE 0.424), \Mo6 0.304 (0.446) and \Mo5 0.312 (0.454), with 84.3, 82.6 and 82.2\,\% of the data points within
$\pm0.5$. These differences are small compared with the gap to the solvent-mean reference (\maeBaselinemolcvIL). Note
that the common set contains only molecules that \Mo5 can predict. The nitriles, pyridines and thiophenes, for which
UNIFAC subgroups are rare and \Mo6 has larger errors than \Mo4, are therefore not included. The choice among the three
definitions is thus decided by the coverage and by the chemical families discussed above rather than by the average error.

\subsection{Neutral molecules: comparison with MOSCED and GC-MOSCED}\label{sec:neutral}

Molecular solvents are the domain of the original \mosced, and every extension has to be measured against it. In
\autoref{tab:neutral}a, we compare our models with the original parameters \cite{Lazzaroni2005} on the \neuNtab data
points whose solute and solvent are both contained in the parameter table of the original model. Since the original
parameters were regressed to data of this kind, this is a comparison of the quality of the fit. The original model has an
MAE of \neuOrig. Our refit of all constants and compound parameters to the much larger data set, which includes the ILs,
does not make this worse for the models with individual molecular parameters. \Mo0 (\neuFitMZero), \Mo1 (\neuFitMOne),
\Mo2 (\neuFitMTwo) and \Mo3 (\neuFitMThree) are at the level of the original model or slightly better, with a smaller
RMSE (0.183--0.194 vs 0.211) and a similar share of data points within 20\,\% of the experimental $\ginf$ (79.8--82.5\,\%
vs 80.6\,\%). A fit of \Mo2 to the neutral data alone gives \neuMtwoOnly, which is the accuracy the model can reach
without the ILs; the joint fits with neutral weight 4 lose at most 0.017 compared with it. The group-contribution models
\Mo4--\Mo6 have larger errors (\neuFitMFour, \neuFitMFive and \neuFitMSix), because the molecules then share group
parameters instead of having five parameters each. In return, these models can predict molecules without any
data. Without the neutral weight, \Mo0 and \Mo1 are clearly worse than the original model (\wNeuMZerowOne and
\wNeuMOnewOne), whereas with weight 2 they reach its accuracy (\wNeuMZerowTwo and \wNeuMOnewTwo; see Supporting
Information, Section~S2).

\input{tables/neutral_compare}

For neutral molecules, the established fully predictive counterpart of \Mo4--\Mo6 is the group-contribution method
GC-MOSCED of Dhakal \emph{et al.} \cite{Dhakal2018GC}. It predicts the parameters of a molecule from its Marrero--Gani
groups and was parameterized on 130 solvents. It cannot treat ILs or molecules with groups for which no contributions are
available, and it is applicable to \gcShareNeu\,\% of the neutral data points of this work (\gcRows data points). On the
data points of the original table, GC-MOSCED has an MAE of \neuGCtab (\neuGCtabN data points). This is clearly above the
error of the original parameters for the same compounds, which is expected since the parameters of GC-MOSCED are group
sums. In \autoref{tab:neutral}b, we compare GC-MOSCED with \Mo4--\Mo6 in the unseen-molecule cross-validation on the
\NcomGC data points that all four can predict, so that our models do not know the molecules at all. For systems in
which both components belong to the 130 training solvents of GC-MOSCED (b1), GC-MOSCED has an advantage, since its
parameters were fitted to exactly these molecules. Nevertheless, \Mo4--\Mo6 predict these systems as unseen molecules
with similar accuracy: \Mo6 reaches the error of GC-MOSCED (\neubOneMSix vs \neubOneGC), and \Mo4 and \Mo5 are slightly
more accurate (\neubOneMFour and \neubOneMFive). If at least one component is outside the training set of GC-MOSCED
(b2), its error increases to \neubTwoGC (RMSE \neubTwoGCrmse), whereas our models reach \neubTwoMFour (\Mo4),
\neubTwoMFive (\Mo5) and \neubTwoMSix (\Mo6), that is, about half. However, this comparison is not entirely fair:
\Mo4--\Mo6 were fitted to tens of thousands of data points, which contain chemically similar molecules for almost every
held-out molecule, whereas GC-MOSCED was parameterized on 130 solvents. It does show, however, that the large data set allows a
group-contribution \mosced with a considerably larger domain than GC-MOSCED, and that our groups transfer better to
molecules outside a small training set.

\subsection{Parameters}

\autoref{tab:universal} compares the refitted universal constants with the original ones. In \Mo1--\Mo3, three terms
of the original model are no longer needed or nearly so. The temperature exponent of the polarity, $e_\tau$, vanishes in \Mo0 and \Mo1
and is small in \Mo2--\Mo4 (0.04--0.07, compared with 0.35 and 0.32 in \Mo5 and \Mo6). The coupling of the association asymmetry
factor to the polarity, $c_4$, vanishes in \Mo0--\Mo3, whereas it is 3.0 in \Mo4 and thus larger than originally (0.68). The dependence of the combinatorial exponent on polarity and
association, $c_8$, is at most $1.1\times10^{-4}$ in \Mo1--\Mo4 and is reduced to about 40\,\% of its original value in
\Mo0. The constant $c_1$ of the polarity asymmetry factor falls from 1.15 to between 0.19 and 0.49. The remaining
constants change considerably, and $c_5$ and $c_6$ differ in particular between the models with individual molecular
parameters (\Mo0--\Mo3) and \Mo4. The temperature exponent of $\alpha$ and $\beta$ lies between 0.43 and 1.13, around
the original value of 0.8, but it is poorly determined by the data: two fits of \Mo1 whose objective functions differ by only
0.01\,\% have exponents of 0.78 and 0.95. The factor $c_3$ in $\psi$, which damps the
polarity term for associating solvents, is about five to twenty times larger than in the original model. The refitted
constants describe the much larger data set, which includes \NILs ILs, better than the original ones. However, they
should not be combined with the literature parameters of individual compounds.

\input{tables/universal}

\begin{figure}[tb]
  \centering
  \includegraphics[width=0.7\textwidth]{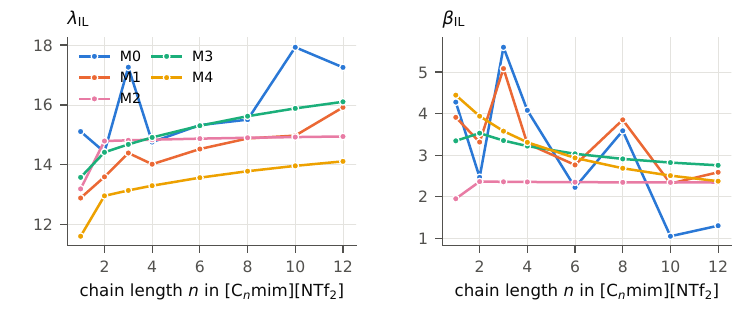}
  \caption{Dispersion parameter $\lambda$ and basicity $\beta$ of the
  1-alkyl-3-methylimidazolium bis(trifluoromethylsulfonyl)imide series as a function of the alkyl chain length,
  for the five main models.}
  \label{fig:cnmim}
\end{figure}

\autoref{fig:cnmim} shows the IL parameters of the [C$_n$mim][NTf$_2$] series. The pseudo-component parameters of
\Mo0 scatter strongly with the chain length. For instance, the basicity drops from about 4 to 1 between $n=4$ and
$n=10$, while the acidity rises from 3 to 6. This reflects the correlation between the parameters of a single IL rather
than a physical trend. The ion parameters of \Mo1 are smoother but still not monotonic, and the basicity varies
irregularly between about 2.3 and 5.1. In the group-contribution models, the parameters vary smoothly with the chain
length from $n=3$ on, whereas the shortest chains deviate somewhat. The dispersion parameter increases with every
additional CH$_2$ group, and the basicity decreases slowly between $n=4$ and $n=12$, from 3.2 to 2.8 in \Mo3 and from 3.3
to 2.4 in \Mo4, although \Mo4 describes the ions in the same way and differs from \Mo3 only in the molecules. The group-contribution parameters are therefore smoother
and physically more plausible than the pseudo-component parameters, even though they describe the data less closely.
The chain-length dependence of the basicity itself, however, is not determined by the data, since its size differs
between \Mo3 and \Mo4. In \Mo3, the decrease results from the fitted group contributions, whose basicity per volume is
lower for the CH$_2$ groups than for the head group. Hence, $\beta=\sum_g n_g F_{g,\beta}/v$ of the cation decreases with
the chain length (3.39 for C$_4$mim and 2.46 for C$_{12}$mim). A basicity of this size for the imidazolium cation is not
physical either, since the cation has no basic site; only the IL average, which weights both ions equally, is constrained
by the data.

The basicity of an IL is mostly determined by its anion and hardly by the cation family. For the 103 ILs with
bis(trifluoromethylsulfonyl)imide, $\beta_\mathrm{IL}$ ranges from 1.9 to 3.9 in \Mo3, with family means between 2.5
(ammonium and phosphonium) and 3.1 (imidazolium) for the main cation families; pyridinium (2.86), pyrrolidinium (2.85),
piperidinium (2.91) and morpholinium (2.73) lie in between. The family means thus differ by about 0.6, compared with
standard deviations of 0.06 to 0.35 within a family. The 19 imidazolium ILs with tetrafluoroborate have
$\beta_\mathrm{IL}=4.94\pm0.30$, which is 1.9 higher than with bis(trifluoromethylsulfonyl)imide. The cations themselves
have family means between 1.9 (phosphonium) and 3.2 (imidazolium) in \Mo3. A few cations are outliers with values of up
to 10.5, mostly protic cations with an N--H group such as tributylammonium (10.5) and pyridinium (9.4). With the
ion-fraction mixing rule, $\beta_\mathrm{IL}=(\beta_\mathrm{cation}+\beta_\mathrm{anion})/2$ for a 1:1 salt. The choice
between the two anions thus changes the basicity of the IL by about 1.9, whereas the cation family changes it by about
$\pm0.3$. This agrees with the experience that the hydrogen-bond
basicity of ILs is governed by the anion. The differences between cation families for the same anion, however, are too
small and too model-dependent to be interpreted chemically.

\subsection{Choice of model and limitations}

The cross-validation results lead to a simple rule for the choice of model, which \om applies automatically. For an IL
contained in the data, we use the pseudo-component parameters of \Mo0, which describe the measured data most closely; for
new solute--solvent pairs with a known IL, \Mo0 and \Mo1 are about equally accurate. For a new combination of known ions
and for a new cation with a known anion, we recommend \Mo2, which is more accurate than \Mo1 and covers more ILs. For a new
anion, \Mo3 is used, which predicts unseen anions more accurately than \Mo4 (\maeMthreeancvIL vs \maeMfourancvIL), and for a
molecule without data, \Mo4. The expected errors in $\lng$ are about 0.18 for new pairs of known compounds,
0.29--0.35 for new ILs and new molecules, and about 0.6 for new anions.

Several limitations remain. Although we refined the fits by basin hopping (see \autoref{sec:fit}), the objective function is not convex, and a
global minimum cannot be guaranteed. Two
optimization paths of the same model differ by \mixNoiseCV in the unseen-IL MAE (see \autoref{sec:validation}), and two
basin-hopping runs of \Mo2 on all data ended in minima whose objective functions differ by 2.4\,\% (see \autoref{sec:fit}).
This limits the resolution of comparisons between models and mixing rules. The weight of the neutral data is a design choice, which
trades a part of the IL accuracy for the accuracy of the neutral systems (see Supporting Information, Section~S2). Anions are described by simple atom types, which do not transfer between chemically different
anions. Finally, amines and halogenated compounds in ILs are predicted poorly by all group-contribution models.

%% file: tables/overview_main.tex
\begin{table}[tb]
\centering
\caption{Mean absolute error in $\lng$ of the five main models for each validation scheme, separately for data points with an IL solvent (IL) and with a molecular solvent (molecular). In brackets: share of the held-out data points (\%) the model can predict, where below 100\,\%. Bold: best value of a row.}
\label{tab:overview}
\small
\begin{tabular}{@{}llrrrrr@{}}
\toprule
Scheme & Rows & \Mo0 & \Mo1 & \Mo2 & \Mo3 & \Mo4 \\
\midrule
Parameters & & 6{,}201 & 5{,}596 & 5{,}016 & 4{,}931 & 831 \\
\midrule
Fit & IL & \textbf{0.135} & 0.155 & 0.207 & 0.226 & 0.268 \\
Fit & molecular & \textbf{0.096} & 0.097 & 0.097 & 0.100 & 0.207 \\
Unseen systems & IL & 0.175 & \textbf{0.174} & 0.222 & 0.240 & 0.272 \\
Unseen systems & molecular & \textbf{0.191 (98)} & 0.194 (98) & 0.196 (98) & 0.199 (98) & 0.236 \\
Unseen ILs & IL & -- & \textbf{0.329 (62)} & 0.348 (93) & 0.344 (96) & 0.374 (96) \\
\quad same 62\,\% of rows & IL & -- & 0.329 & \textbf{0.297} & 0.306 & 0.339 \\
Unseen anions & IL & -- & -- & -- & \textbf{0.575 (78)} & 0.610 (78) \\
Unseen molecules & IL & -- & -- & -- & -- & 0.302 (92) \\
Unseen molecules & molecular & -- & -- & -- & -- & 0.288 (99) \\
\bottomrule
\end{tabular}
\end{table}

%% file: tables/neutral_compare.tex
\begin{table}[tb]
\centering
\caption{Neutral systems: mean absolute error (MAE), root mean square error (RMSE) in $\lng$ and share of points within 20\,\% of the experimental $\gamma^\infty$. (a) Data points whose solute and solvent are both in the parameter table of the original \mosced \cite{Lazzaroni2005}; the new models are fitted to all data with neutral weight 4. (b) Data points that the group-contribution model GC-MOSCED \cite{Dhakal2018GC} can predict and that the models M4--M6 predict for held-out molecules (unseen-molecule cross-validation); in (b1) both components are in the 130 solvents on which GC-MOSCED was parameterized, so that these data points are in-sample for GC-MOSCED, in (b2) at least one is not. GC-MOSCED cannot predict all data points of (a) ($N$ column).}
\label{tab:neutral}
\small
\begin{tabular}{@{}lrrrr@{}}
\toprule
Model & $N$ & MAE & RMSE & within 20\,\% \\
\midrule
\multicolumn{5}{@{}l}{\textit{(a) Systems of the original \mosced table}}\\
Original \mosced & 6{,}690 & 0.134 & 0.211 & 80.6 \\
GC-MOSCED (same rows) & 6{,}658 & 0.250 & 0.355 & 58.1 \\
M2, neutral data only & 6{,}690 & \textbf{0.115} & 0.169 & 82.9 \\
\Mo0, fit & 6{,}690 & 0.121 & 0.183 & 82.5 \\
\Mo1, fit & 6{,}690 & 0.126 & 0.186 & 81.7 \\
\Mo2, fit & 6{,}690 & 0.125 & 0.185 & 82.1 \\
\Mo3, fit & 6{,}690 & 0.132 & 0.194 & 79.8 \\
\Mo4, fit & 6{,}690 & 0.189 & 0.279 & 68.4 \\
\Mo5, fit & 6{,}690 & 0.183 & 0.263 & 68.0 \\
\Mo6, fit & 6{,}690 & 0.182 & 0.271 & 69.1 \\
\midrule
\multicolumn{5}{@{}l}{\textit{(b1) GC-MOSCED training molecules}}\\
GC-MOSCED & 7{,}655 & 0.313 & 0.522 & 53.7 \\
\Mo4, unseen molecules & 7{,}655 & 0.298 & 0.481 & 53.0 \\
\Mo5, unseen molecules & 7{,}655 & \textbf{0.296} & 0.450 & 53.2 \\
\Mo6, unseen molecules & 7{,}655 & 0.313 & 0.562 & 52.6 \\
\midrule
\multicolumn{5}{@{}l}{\textit{(b2) at least one molecule outside its training set}}\\
GC-MOSCED & 11{,}536 & 0.510 & 1.106 & 46.7 \\
\Mo4, unseen molecules & 11{,}536 & \textbf{0.263} & 0.450 & 59.4 \\
\Mo5, unseen molecules & 11{,}536 & 0.273 & 0.484 & 59.9 \\
\Mo6, unseen molecules & 11{,}536 & 0.280 & 0.500 & 59.1 \\
\bottomrule
\end{tabular}
\end{table}

%% file: tables/universal.tex
\begin{table}[tb]
\centering
\caption{Universal constants of the original \mosced \cite{Lazzaroni2005} and refitted for the five main models. Values below $10^{-5}$ are given as 0.}
\label{tab:universal}
\small
\begin{tabular}{@{}lrrrrrr@{}}
\toprule
Constant & Original & \Mo0 & \Mo1 & \Mo2 & \Mo3 & \Mo4 \\
\midrule
$e_\alpha=e_\beta$ & 0.8 & 0.433 & 0.947 & 1.13 & 0.56 & 0.583 \\
$e_\tau$ & 0.4 & 0 & 0 & 0.0689 & 0.0632 & 0.0398 \\
$c_1$ & 1.15 & 0.387 & 0.485 & 0.396 & 0.187 & 0.348 \\
$c_2$ & 0.00234 & 0.00444 & 0.00382 & 0.00667 & 0.00566 & 0.00276 \\
$c_3$ & 0.00263 & 0.0222 & 0.0286 & 0.0371 & 0.0498 & 0.0134 \\
$c_4$ & 0.68 & 0 & 0 & 0 & 0 & 2.98 \\
$c_5$ & 2.4 & 1.82 & 1.69 & 1.55 & 1.47 & 3.36 \\
$c_6$ & 0.00269 & 0.0104 & 0.00375 & 0.00339 & 0.00213 & 2.58\,e$-$4 \\
$c_7$ & 0.953 & 1.14 & 0.99 & 0.966 & 1 & 0.909 \\
$c_8$ & 0.00231 & 9.49\,e$-$4 & 0 & 0 & 1.14\,e$-$4 & 0 \\
\bottomrule
\end{tabular}
\end{table}

%% file: sections/conclusions.tex
In this work, we extended MOSCED to ionic liquids, which we describe by their ions instead of as pseudo-components. To
do so, we compiled and reviewed 95,127 limiting activity coefficients, of which \NrowsUsed are used in the fits, and parameterized a sequence of models
simultaneously for ILs and molecular compounds, from ion parameters via group contribution for the ions to a fully
predictive group-contribution model.

Ion parameters describe the IL data almost as well as one parameter set per IL (\maeMonefitIL vs \maeMzerofitIL in
$\lng$) and can predict new combinations of known ions. By weighting the data points with a molecular solvent four times
in the fit, the refit describes the neutral systems of the original \mosced at least as accurately as the original
parameters (\neuFitMOne for \Mo1 and \neuFitMZero for \Mo0, compared with \neuOrig). This comes at a small cost for the
ILs (\wILMOnewFour instead of \wILMOnewOne for \Mo1); without the weight, the neutral error is \wNeuMOnewOne. We also
found that the choice of the mixing rule is important. Averaging the hydrogen-bond acidity and basicity of the ions with ion fractions and
all other parameters with volume fractions lowers the fit error of the ion-parameter model from \mixMoneAfit\ to
\mixMoneGfit\ without additional parameters, far above the optimization noise, and also lowers its error for unseen ILs
(from \mixMoneAcv\ to \mixMoneGcv). Ion fractions for all parameters and a role assignment of acidity to the cation and
basicity to the anion predict unseen ILs about as well, but fit the data less closely. For the cation-group model, the
rule lowers the fit error but not the error for unseen ILs.

Group contribution for the cations predicts unseen ILs more accurately than ion parameters and for more ILs
(\maeMtwoilcvIL for \covMtwoilcvIL\,\% of the data; \maeMtwoilcvcommonIL vs \maeMoneilcvcommonIL on the same data points),
with fewer large errors. Group contribution for the anions extends the predictions to new anions, although with larger errors
(\maeMthreeancvIL for \Mo3 and \maeMfourancvIL for \Mo4), since anions are small and chemically diverse. With group contribution also for the molecules, a
model with \NparMfour parameters predicts molecules without any data with errors of \maeMfourmolcvIL in ILs and
\maeMfourmolcvMol in molecular solvents. For neutral molecules that are not part of the training set of GC-MOSCED, our
models predict unseen molecules with errors of \neubTwoMFour (\Mo4) to \neubTwoMSix (\Mo6), compared with \neubTwoGC
for GC-MOSCED. Atom types with a short environment code are as accurate on average as the classical UNIFAC-based groups
and cover all chemical families. In ILs, they transfer better to thiophenes, pyridines and amines, whereas the UNIFAC groups are
more accurate for halogenated compounds. Finally, refitting the universal constants to the large data set removes the
temperature dependence of the polarity in \Mo0 and \Mo1 (and nearly in \Mo2--\Mo4) and the polarity contribution to the
association asymmetry factor in \Mo0--\Mo3, and it strongly reduces the polarity and association dependence of the
combinatorial exponent.

All models are available in \om, which selects the most accurate applicable model for a given solute--solvent pair.
All experimental data is available in the supporting information.